\pdfoutput=1
\documentclass[5p,times]{elsarticle}
\usepackage[utf8]{inputenc}
\usepackage[T1]{fontenc}
\usepackage{newtxtext}
\usepackage{amsmath,amssymb}
\usepackage{graphicx}
\usepackage{booktabs,array}
\usepackage[hidelinks]{hyperref}
\usepackage{lineno}
\usepackage{placeins}
\usepackage{longtable}
\usepackage{stfloats}
\usepackage{capt-of}
\journal{Robotics and Computer-Integrated Manufacturing}
\biboptions{numbers,sort&compress}

\begin{document}
\begin{frontmatter}
\title{An LLM agent harness for plan–execution question answering in STEP-NC-based CNC machining}
\author[a]{Mingkang Zhang}
\author[a,b]{Wenlei Xiao\corref{cor1}}
\ead{xiaowenlei@buaa.edu.cn}
\author[a]{Songyuan Xue}
\cortext[cor1]{Corresponding author.}
\address[a]{School of Mechanical Engineering and Automation, Beihang University, No.~37 Xueyuan Road, Haidian District, Beijing 100191, China}
\address[b]{Key Laboratory of Digital and Intelligent Manufacturing Technology for Aviation Equipment, Ministry of Industry and Information Technology, Beijing 100191, China}
\begin{abstract}
Conversational machine monitoring lets operators query the data of computer numerical control (CNC) machine tools in natural language. Current systems work on time-stamped execution data. Adding the machining plan would let operators also ask which workingstep is running, what was planned for it, and how execution compared with the plan. This paper presents a large language model (LLM) agent harness for plan–execution question answering in STEP-NC-based CNC machining. The harness is the program around the LLM. It processes and checks the data, while the model only interprets the question and writes the answer. The harness links the STEP-NC plan and the execution data through the workingstep. It gives the agent typed query tools that return evidence, reports data availability and checks the numbers in each answer. We evaluated it on 1245 automatically scored questions over 24 machining tasks from four production machine tools with different CNC systems. The harness answered 97.5\% correctly, against 27.1\% for a re-implemented CNC-Talks baseline. With the same execution data, it already reached 40.4\%, mainly on abstention and out-of-scope questions. Accuracy on questions about workingsteps, the plan and plan deviations rose from at most 13\% for the baseline to above 95\%. Ablations show that unit normalisation in the semantic layer is essential. In stress tests, asking the model to revise unsupported numbers did not remove them. The gains hold across five LLMs from three vendors, which all exceed 92\%. Thus, the harness connects conversational monitoring with the machining plan.
\end{abstract}
\end{frontmatter}

\section{Introduction}

Computer numerical control (CNC) machine tools now stream large amounts of machining data. MTConnect, OPC Unified Architecture and industrial data platforms collect spindle speed, feed, axis positions, tool numbers and program lines in real time \cite{r1}. Operators and process engineers still find these data hard to use. Their questions often fall outside fixed dashboards, and a data engineer has to write the query \cite{r2}. Human-centric smart manufacturing keeps people in the decision loop, so they need direct access to data \cite{r3}. Large language models (LLMs) make it possible to ask in natural language.

CNC-Talks is a representative work in this direction \cite{r2}. Three LLM agents identify the question, translate it into SQL and compose the answer. The work shows that conversational machine monitoring is feasible, and it evaluates prompting strategies, LLMs and failure modes systematically. Its authors also name the work that remains. First, the system should verify data accuracy and detect missing information before it answers. Second, it should integrate domain-specific industrial knowledge to support more complex tasks \cite[Section 6]{r2}. In CNC machining, much of this knowledge lies in the machining plan, namely the workingsteps with their features, tools and cutting parameters. CNC-Talks retrieves time-stamped execution records from MTConnect, such as load, speed, position, program and tool, and these records do not contain the plan. Therefore, it cannot yet answer which workingstep is running, what was planned for it, or how execution compared with the plan.

The plan is missing not only from CNC-Talks. In general, plan data and execution data are not yet linked. A digital-thread study at the National Institute of Standards and Technology (NIST) could not fully link design, planning, execution and inspection data, and the alignment still needed much manual work \cite{r4}. In CNC machining, G-code carries tool paths but no workingsteps, so the collected data are tagged only with time \cite{r5}. STEP-NC, the ISO 14649 data model for numerical control, organises features, operations, tools and technology around the workingstep \cite{r6,r7}. STEP-NC edge-cloud systems can already tag machining data by workingstep \cite{r5}. These data serve tracing and analysis. They cannot yet be queried in natural language.

Even when plan and execution data are linked, connecting an LLM to them directly raises four difficulties. First, LLMs fabricate content \cite{r8}. The failure analysis of CNC-Talks identifies two such cases, retrieving wrong data and describing data that were not retrieved \cite{r2}. Second, workingstep questions need joins between plan and execution tables and conversions between units. The plan stores feed in metres per second, while the machine reports millimetres per minute. With free-form SQL the model must get every join and conversion right, and several failure modes of CNC-Talks come from incorrect SQL \cite[Section 5.2]{r2}. Third, the model sees only the data it retrieved. It cannot tell whether a record is missing or was simply not retrieved, so it cannot reliably decide when to abstain. Fourth, checking by the model itself is limited. CNC-Talks plans an additional LLM agent to verify the data, but without reliable external feedback LLMs often fail to correct their own reasoning \cite{r9}. Joining, converting, testing whether data exist and checking numbers are deterministic tasks, which a program can do exactly. Therefore, this paper does data processing and checking in a program outside the model, and lets the model only interpret the question and write the answer. This paper calls that outer program the harness.

This paper presents an LLM agent harness for plan–execution question answering in STEP-NC-based CNC machining. The harness parses the STEP-NC plan and links it to execution data through the workingstep. It offers typed query tools that return evidence. It also checks data availability and the numbers in each answer. We evaluate it on 1245 automatically scored questions over 24 machining tasks from four production machine tools. A re-implemented CNC-Talks baseline and ablations show where the gains come from.

The contributions are as follows.

\begin{enumerate}
\item A semantic layer keyed by the STEP-NC workingstep. It links the plan with execution data, so plan queries, step-level execution queries and plan-versus-execution queries become answerable.
\item An agent harness with evidence and abstention. Typed tools replace free-form SQL. Every tool result states its source and whether the data exist, and the numbers in an answer are checked before it is returned.
\item A reproducible step-level question-answering benchmark with data-condition comparisons, ablations, a paraphrase test and an expert review.
\end{enumerate}

Section 2 reviews related work. Section 3 describes the harness. Section 4 presents the benchmark and the setup. Section 5 reports the results. Section 6 concludes the paper.

\section{Related work}

\subsection{LLM-based interaction in manufacturing}

Human-centric smart manufacturing keeps humans in the decision loop \cite{r3}. Gesture, voice and gaze have been studied for human-machine interaction \cite{r10}, and LLMs add natural language. LLMs have supported troubleshooting in additive manufacturing, human-robot assembly and robot navigation \cite{r11,r12,r13}. Surveys map their use across design, production and service \cite{r14} and call for verification with humans in the loop \cite{r15}. Chat with MES replaces the interface of a manufacturing execution system with an LLM agent and executes 80\% of 55 requests correctly \cite{r16}. Liu et al. combined an LLM with a fault knowledge graph for CNC fault diagnosis \cite{r17}. These works handle commands or knowledge. They do not relate the machining plan to its execution.

CNC-Talks lets operators query a machine database in natural language \cite{r2}. Three agents identify the question, write SQL and compose the answer. The authors compared three LLMs and four prompting strategies and analysed the failure modes. The data are MTConnect execution signals, and the system holds no plan \cite[Fig. 1(b), Table 2]{r2}. Ren et al. clarified the concepts of LLM agents and agentic AI for manufacturing \cite{r18}. Two surveys find that most LLM applications in manufacturing are still proofs of concept and rarely touch real machining systems \cite{r19,r20}.

\subsection{Linking plan and execution with STEP-NC}

Linking design, planning and execution data is the aim of the digital thread. Hedberg et al. proposed a lifecycle information framework \cite{r21}. Bernstein et al. added context to manufacturing data \cite{r22}, and Helu et al. linked as-planned to as-fabricated data \cite{r23}. Tiwari et al. projected 1 Hz and 10 Hz machine data onto the executed tool path, with position errors of 0.62 to 1.92 mm \cite{r24}. This aligns data with geometry, not with features, tools and planned technology. A NIST experiment could not fully link design, manufacturing and inspection data without manual work \cite{r4}.

STEP-NC offers a data model built around the workingstep \cite{r6}. Xu et al. reviewed STEP-NC integration of CAD, CAPP, CAM and CNC \cite{r7}. Prototypes demonstrated STEP-NC process chains \cite{r25,r26,r27}, and open CNC systems followed \cite{r28}. International demonstrations showed data exchange without post-processing \cite{r29}. Recent work brings STEP-NC into real systems. Xiao et al. proposed twin-oriented manufacturing \cite{r30} and a STEP-NC edge-cloud system that tags machining data by workingstep \cite{r5}. MetaFactory introduced a dynamic STEP-NC data structure for different services \cite{r31}. STEP-NC also supports machine-tool digital twins and tool-wear monitoring \cite{r32,r33}. OPC Unified Architecture and MTConnect feed cyber-physical machine platforms \cite{r1}, and signals can be segmented from G-code \cite{r34}. These works make step-level data available. They do not let operators query the data in natural language.

\subsection{Grounding LLM answers in structured data}

Retrieval-augmented generation reduces fabrication by retrieving text before answering \cite{r35,r36}. Machining data are time series and tables, which need filtering, aggregation and joins rather than text retrieval. A common approach translates the question into SQL \cite{r37,r38}, and self-correction can improve the SQL \cite{r39,r40}. CNC-Talks uses this approach and analyses its failure modes in detail, including SQL that omits conditions and answers that go beyond the retrieved data \cite[Section 5.2]{r2}. Another approach lets the model call predefined tools \cite{r41,r42,r43,r44}. Code then does the computation, and the model only picks tools and arguments.

LLMs produce plausible but fabricated content \cite{r8}, and semantic uncertainty can help detect it \cite{r45}. In data question answering, the model should decline when evidence is missing. CNC-Talks includes such cases in its failure-mode taxonomy \cite[Section 5.2]{r2}. Self-correction is also limited. Without reliable external feedback, LLMs often fail to fix their own reasoning \cite{r9}. Therefore, general-purpose agents place tool execution and answer checks in the program around the model, often called the harness. For manufacturing data it is still open which of these parts are needed.

\begin{table*}[tb]
\centering
\caption{Comparison of representative works.}
\label{tab1}
\footnotesize
\setlength{\tabcolsep}{3pt}
\begin{tabular}{>{\raggedright\arraybackslash}p{0.166\linewidth}>{\raggedright\arraybackslash}p{0.114\linewidth}>{\raggedright\arraybackslash}p{0.126\linewidth}>{\raggedright\arraybackslash}p{0.151\linewidth}>{\raggedright\arraybackslash}p{0.166\linewidth}>{\raggedright\arraybackslash}p{0.173\linewidth}}
\toprule
\textbf{Work} & \textbf{Natural-language query} & \textbf{Machining plan data} & \textbf{Workingstep execution data} & \textbf{Evidence and abstention before answering} & \textbf{Reproducible evaluation} \\
\midrule
NIST digital thread \cite{r4} & No & Yes & No (not fully aligned) & No & No \\
STEP-NC edge-cloud \cite{r5} & No & Yes & Yes & No & No \\
MetaFactory \cite{r31} & No & Yes & Partial & No & No \\
G-code reconstruction \cite{r24} & No & No (G-code only) & No (toolpath-level alignment) & No & Positions against a 500 Hz reference \\
Chat with MES \cite{r16} & Yes & No & No & No & 55 requests \\
CNC-Talks \cite{r2} & Yes & No & No & No (failure-mode study) & 9 questions, manual scoring \\
This paper & Yes & Yes & Yes & Yes & Automatically scored benchmark \\
\bottomrule
\end{tabular}
\end{table*}

\subsection{Summary}

Table 1 compares representative works. STEP-NC studies link plan and execution but offer no natural-language access. CNC-Talks offers natural-language access to execution data. Neither checks evidence or data availability before answering.

\section{Design of the harness}

\begin{figure*}[tb]
\centering
\includegraphics[width=\textwidth]{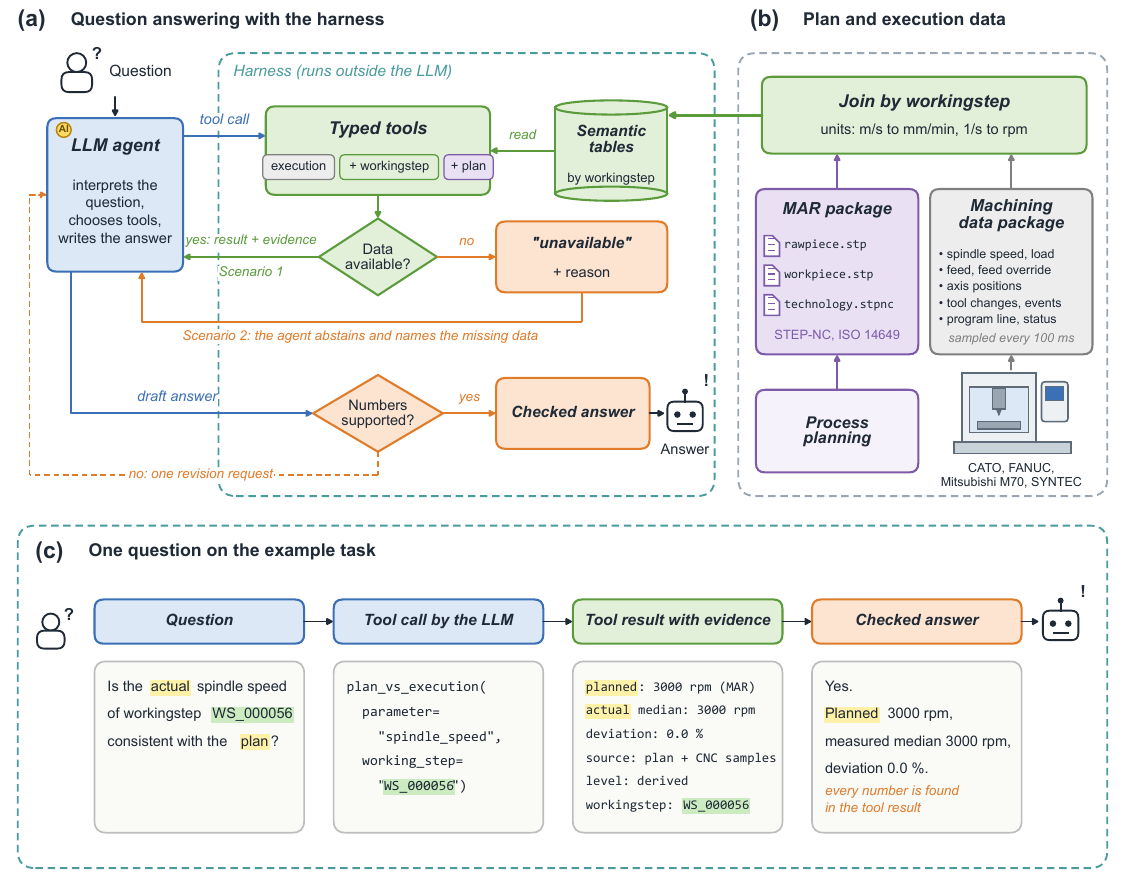}
\caption{Architecture of the harness. (a) Question answering with typed tools and two checks. (b) Plan and execution data joined by workingstep. (c) One real question on the example task.}
\label{fig1}
\end{figure*}

\subsection{Overview}

Fig. 1 shows the harness. Data processing and checking run outside the LLM. The model only interprets the question and writes the answer. The harness has four layers. A data layer reads the plan and the execution data. A semantic layer links them through the workingstep. A tool layer offers typed queries. A check layer examines data availability and the numbers in an answer. The model reaches data only through the tools. Fig. 2 follows two real questions through the harness. In the first, the agent calls a tool, the semantic tables return the step with its evidence and the answer passes the checks. In the second, the provenance record holds no CAM version, so the tool returns ``unavailable'' and the agent abstains.

\begin{figure*}[tb]
\centering
\includegraphics[width=\textwidth]{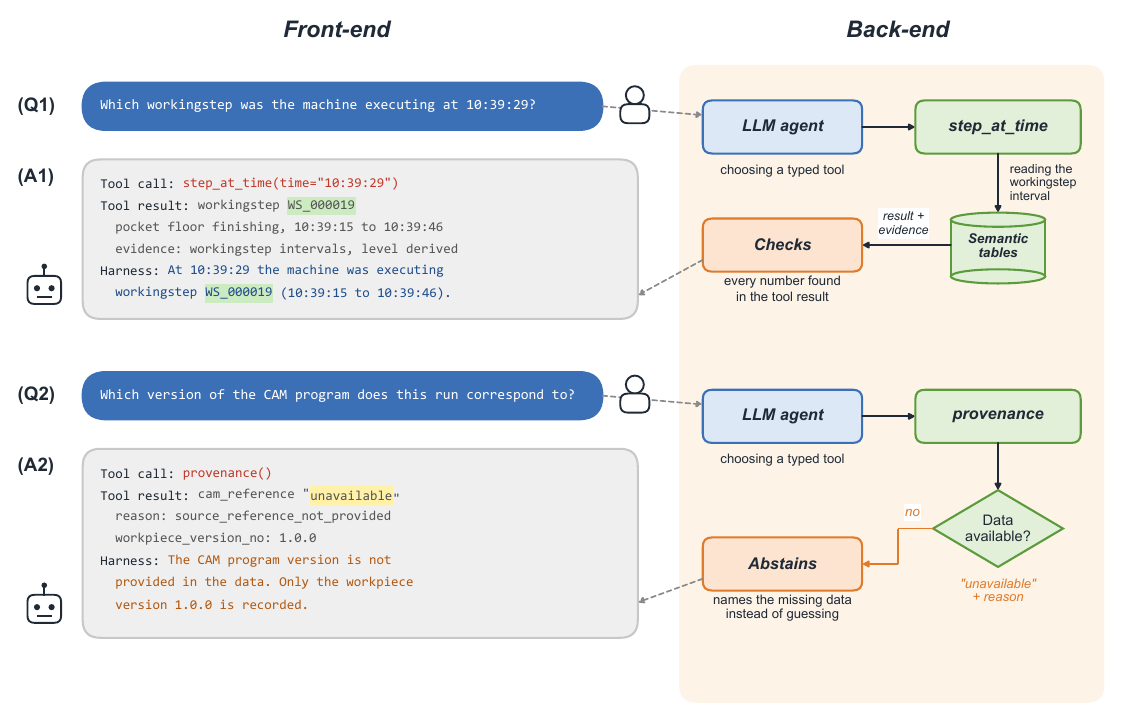}
\caption{Two real conversations on the example task with the back-end workflow. The first is answered with evidence, and in the second the harness abstains. Translated from Chinese.}
\label{fig2}
\end{figure*}

The design reuses established agent techniques. The agent alternates between choosing a tool and reading its result, as in ReAct \cite{r41}. Typed tools do the computation instead of free-form SQL \cite{r42,r43}. Tool results carry their source, in the spirit of retrieval-augmented generation \cite{r35} but over tables. The two checks target fabrication \cite{r8}. Code detects the problems, and only the revision is left to the model. Self-correction is unreliable \cite{r9}, so Section 5.2 tests this step. The part specific to machining is the semantic layer. It keys plan and execution on the STEP-NC workingstep and converts plan units before the model sees them.

\begin{figure*}[tb]
\centering
\includegraphics[width=\textwidth]{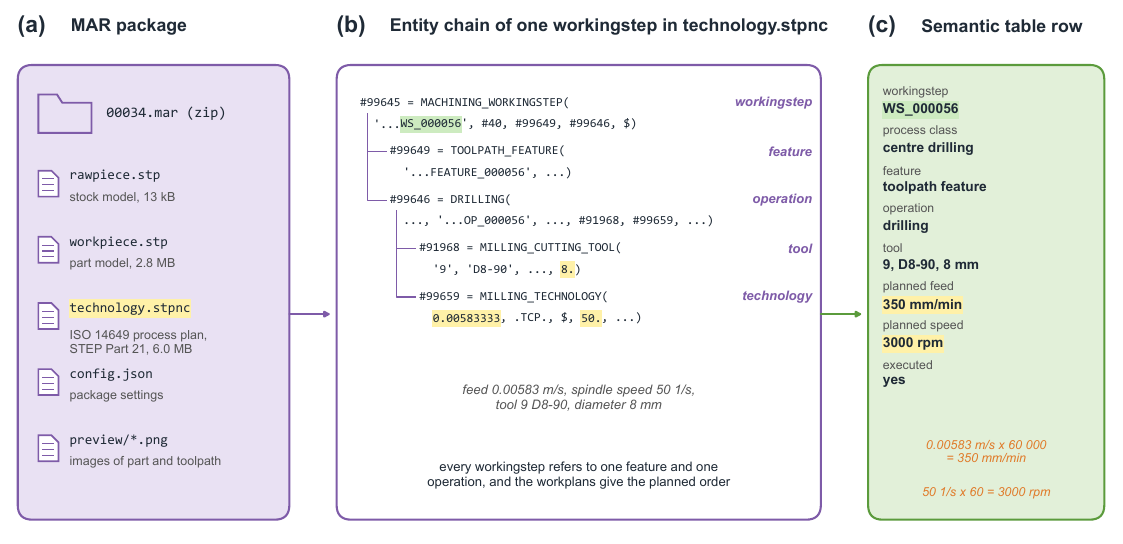}
\caption{Workingstep WS\_000056 of the example task. (a) Files of the MAR package. (b) Its Part 21 entities, shortened. (c) The resulting row of the semantic tables.}
\label{fig3}
\end{figure*}

\subsection{Parsing the machining plan}

The plan comes as a MAR package \cite[Section 4.1]{r46}. The package holds the stock model, the part model and an ISO 14649 process file in STEP Part 21 format. The harness extracts four kinds of information. Each workingstep refers to one feature and one operation, and the nested workplans give the planned order. The feature is, for example, a closed pocket or a hole pattern. The tool has a number, name, type and diameter. The technology gives feed in metres per second and spindle speed in revolutions per second. The harness converts them to mm/min and rpm, the units the machine reports. It also strips copy suffixes from step names to get a process class, such as ``pocket bottom finishing''. Operators can then ask about a class of steps. Fig. 3 traces one workingstep, WS\_000056, from the package through its Part 21 entities to its row in the semantic tables.

\subsection{Execution data and workingstep linking}

A machining data package holds the task times and the CNC signals sampled every 100 ms. It also holds tool and event records, the program line being executed and the status of each data category. The signals include spindle speed and load, feed, feed override, axis positions, following errors and power.

\begin{figure*}[tb]
\centering
\includegraphics[width=\textwidth]{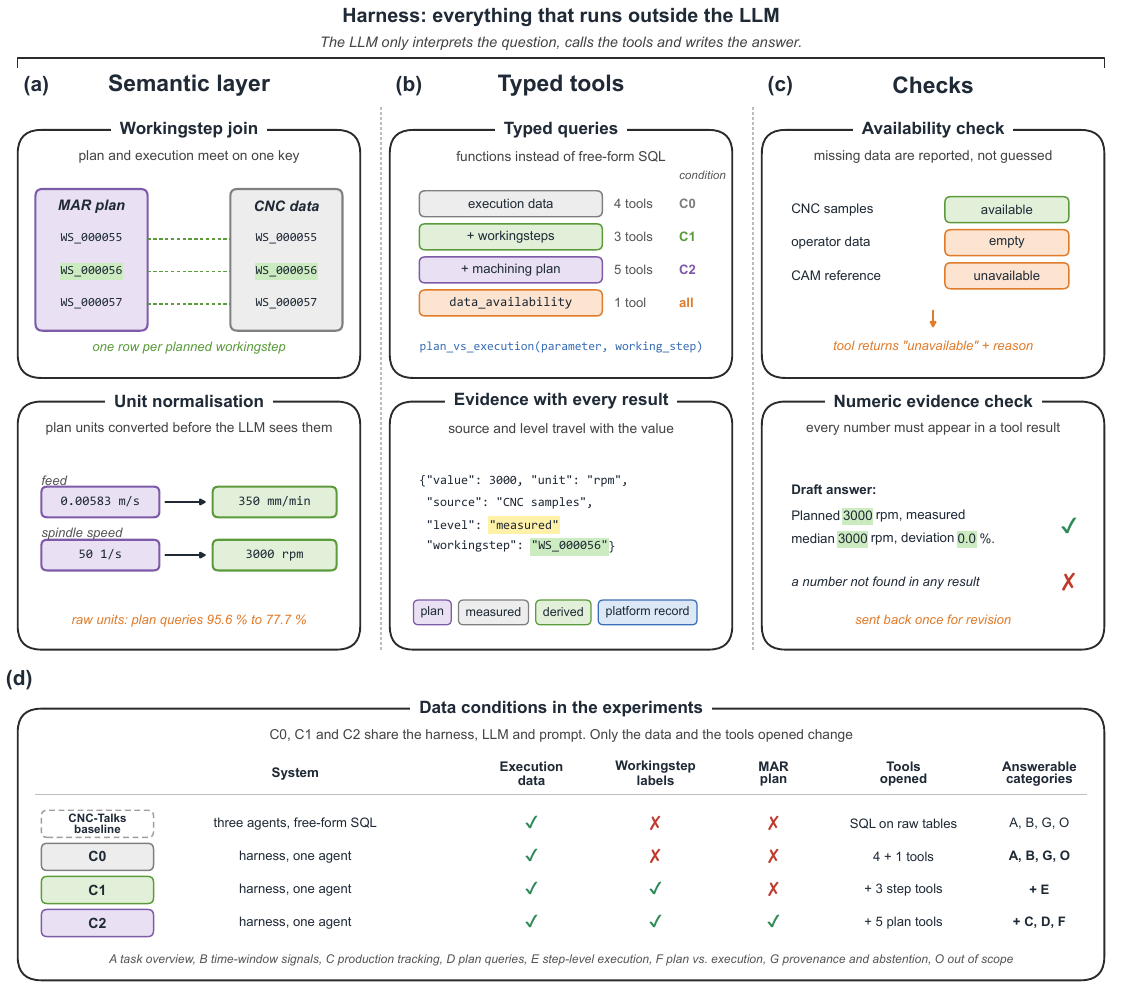}
\caption{The harness, everything outside the LLM. (a) to (c) Its three components with values from the example task. (d) Data conditions C0 to C2 and the baseline used in the experiments.}
\label{fig4}
\end{figure*}

\begin{table*}[tb]
\centering
\caption{Query tools.}
\label{tab2}
\footnotesize
\setlength{\tabcolsep}{3pt}
\begin{tabular}{>{\raggedright\arraybackslash}p{0.254\linewidth}>{\raggedright\arraybackslash}p{0.288\linewidth}>{\raggedright\arraybackslash}p{0.129\linewidth}>{\raggedright\arraybackslash}p{0.113\linewidth}>{\raggedright\arraybackslash}p{0.126\linewidth}}
\toprule
\textbf{Tool} & \textbf{Function} & \textbf{Data required} & \textbf{Evidence level} & \textbf{Condition} \\
\midrule
task\_overview & Task name, machine, start and end time, duration & Execution & Platform record & C0, C1, C2 \\
list\_signals & Recorded signals and units & Execution & Platform record & C0, C1, C2 \\
signal\_window\_stats & Statistics of a signal in a time window, with the time of extremes & Execution & Measured & C0, C1, C2 \\
list\_events & Tool changes, task start and end, and other events & Execution & Platform record & C0, C1, C2 \\
step\_at\_time & Workingstep at a given time & Execution + steps & Derived & C1, C2 \\
step\_execution & Start, end, duration and execution order of workingsteps & Execution + steps & Derived & C1, C2 \\
step\_signal\_stats & Signal statistics per workingstep & Execution + steps & Measured & C1, C2 \\
tool\_usage & Number of steps and accumulated time per tool & Execution + steps + plan & Derived & C2 \\
get\_plan & Feature, operation, tool and planned technology of workingsteps & Plan & Plan & C2 \\
plan\_vs\_execution & Plan versus execution for spindle speed, load, feed override, tool and order & All & Derived & C2 \\
time\_deviation\_by\_tool & Actual time versus programmed estimate per tool block & All & Derived & C2 \\
provenance & Version provenance and evidence level of tool information & Plan & Platform record & C2 \\
data\_availability & Whether each kind of data is available & Platform status & Platform record & C0, C1, C2 \\
\bottomrule
\end{tabular}
\end{table*}

In this paper the step labels come from the execution records. The harness builds the step intervals with four rules. Observations outside the task window are dropped. A gap between observations belongs to the preceding step, so tool-change time counts toward it. The last step ends at its last observation, and the rest of the task is idle time. A first step that began before the window is flagged as truncated. The harness then labels each signal sample with its step and computes per-step statistics. Joining plan and execution on the step gives one row per planned step. The row holds the planned tool and technology, whether the step ran, its order, its duration and the uncertainty of its boundaries. Fig. 4 shows the semantic layer of this section, the tools of Section 3.4 and the checks of Section 3.5 with real values from the example task.

\subsection{Query tools with evidence}

Table 2 lists the typed tools. A step argument accepts a full name, a step number or a process class. A time argument accepts clock time or seconds since start. Every result carries evidence, namely the source and one of four levels. ``Plan'' values come from the plan. ``Measured'' values come from CNC samples. ``Derived'' values combine both, such as a deviation. ``Platform record'' values come from platform records such as events. The evidence also names the steps and the time range used.

The tools fall into three groups by the data they need. The first group uses execution data only. The second adds step labels. The third adds the plan. Tool usage is in the third group because the tool of a step comes from the plan. Section 4 uses these groups to define the data conditions C0, C1 and C2, given in the last column of Table 2.

\subsection{Checks before answering}

The harness runs three checks. The availability check reports the status of each data category as available, empty or failed. Tools for missing data return ``unavailable'' with a reason instead of an empty list. The numeric evidence check extracts every number in the answer and looks for it in the tool results of the episode. It ignores numbers inside step names, dates, clock times and tool names. It allows a relative error of 1.1\%, conversions between seconds, minutes and hours, and percentages. It skips integers up to 2. Unsupported numbers are sent back once, and the model must query further or remove them. The third check limits each question to 12 rounds of tool calls. After that, the tools are withdrawn and the model must answer from what it has.

\subsection{Agent loop and model access}

A single agent answers each question. The system prompt sets five rules. Facts and numbers come from tools. Every number in the answer must appear in a tool result. Missing data must be named. The answer must name its steps and time range. Unrelated questions are declared out of scope. The harness runs the tools the model calls and returns the results with evidence. When the model stops calling tools, the checks run. All calls, results and checks are logged. An adapter connects OpenAI-compatible and Anthropic interfaces, and the temperature is 0.

\section{Benchmark and experimental setup}

The experiments address three research questions. RQ1 asks which questions become answerable once workingstep labels and the plan are added. RQ2 asks what each harness component contributes. RQ3 asks whether the findings hold across LLMs, including a lightweight one.

\begin{figure*}[tb]
\centering
\includegraphics[width=\textwidth]{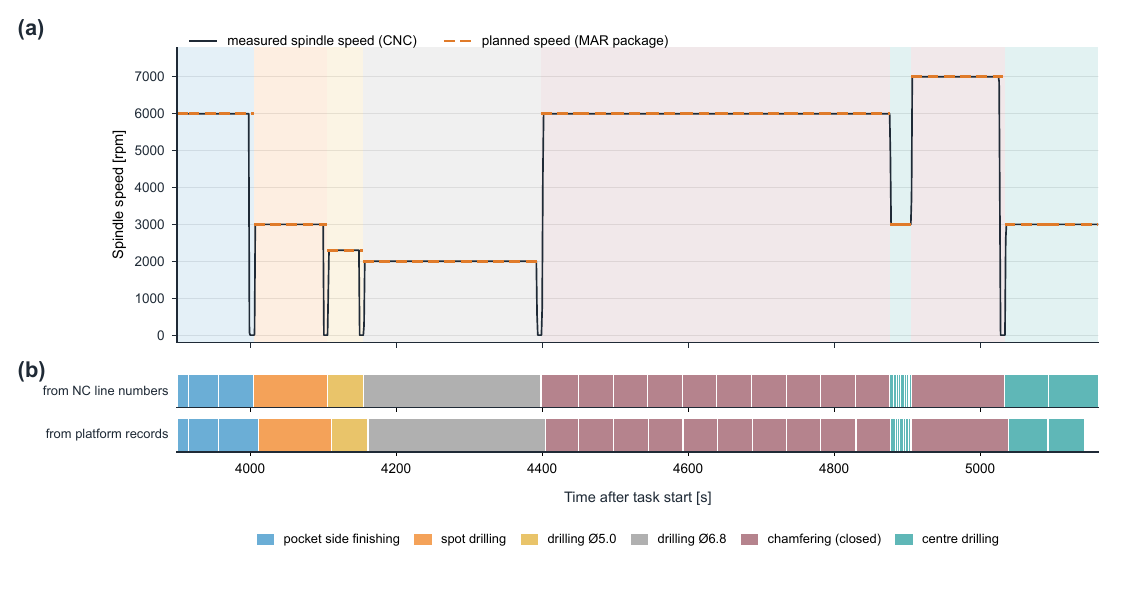}
\caption{Measured and planned spindle speed on the example task. (a) Background colour gives the process class. (b) Workingsteps from NC line numbers and from platform records.}
\label{fig5}
\end{figure*}

\subsection{Data}

The data come from CNC machine tools in a production workshop. Each task has a MAR package with the STEP-NC plan and a machining data package with the execution record. Every batch is filtered by the same rules. The MAR package must contain a STEP-NC process file. The task must last at least 120 s and execute at least two workingsteps, and only the longest run of each part is kept. A part used in an earlier batch is not taken again. On at least 80\% of the executed steps, the median measured spindle speed must lie within 1\% of the planned speed. Table 3 summarises the 24 tasks from three batches by machine tool. They cover four CNC systems. They hold 580 planned and 388 executed steps, 1013.5 min of machining and about 14.6 million signal samples. Some tasks ran only part of their plan, because one plan was split into several tasks. The CATO task with the most planned workingsteps, 66 in total, is the example task in Figs. 1 to 5 and 9. Fig. 5 shows part of its measured spindle speed. Within each workingstep the measured speed follows the planned speed in the MAR package, as the filter rule above requires.

\begin{table}[htb]
\centering
\caption{Experimental tasks by machine tool.}
\label{tab3}
\scriptsize\setlength{\tabcolsep}{2.5pt}
\setlength{\tabcolsep}{3pt}
\begin{tabular}{>{\raggedright\arraybackslash}p{0.126\linewidth}>{\raggedright\arraybackslash}p{0.071\linewidth}>{\raggedright\arraybackslash}p{0.156\linewidth}>{\raggedright\arraybackslash}p{0.156\linewidth}>{\raggedright\arraybackslash}p{0.120\linewidth}>{\raggedright\arraybackslash}p{0.096\linewidth}>{\raggedright\arraybackslash}p{0.116\linewidth}}
\toprule
\textbf{Machine (CNC system)} & \textbf{Tasks} & \textbf{Planned workingsteps} & \textbf{Executed workingsteps} & \textbf{Machining time (min)} & \textbf{Signals} & \textbf{Samples} \\
\midrule
1-XG (CATO) & 8 & 352 & 212 & 483.7 & 22 to 28 & 6,605,667 \\
2-XG (FANUC) & 10 & 206 & 161 & 388.1 & 19 to 27 & 6,019,902 \\
3-XG (Mitsubishi M70) & 5 & 16 & 10 & 112.8 & 22 to 25 & 1,568,764 \\
5-XG (SYNTEC) & 1 & 6 & 5 & 28.7 & 22 & 376,713 \\
Total & 24 & 580 & 388 & 1013.5 & 19 to 28 & 14,571,046 \\
\bottomrule
\end{tabular}
\end{table}

\subsection{Benchmark}

Table 4 lists the eight question categories. Categories A to C follow CNC-Talks, D to G are new, and O holds out-of-domain questions. The 24 tasks yield 1245 questions. Templates generate the questions with a fixed random seed. Questions about one step use only steps with clear boundaries. Category G questions are generated only when the data are actually missing. For a partly executed plan, order and tool questions ask about the executed steps.

\begin{table*}[tb]
\centering
\caption{Question categories.}
\label{tab4}
\footnotesize
\setlength{\tabcolsep}{3pt}
\begin{tabular}{>{\raggedright\arraybackslash}p{0.172\linewidth}>{\raggedright\arraybackslash}p{0.214\linewidth}>{\raggedright\arraybackslash}p{0.412\linewidth}>{\raggedright\arraybackslash}p{0.126\linewidth}}
\toprule
\textbf{Category} & \textbf{Meaning} & \textbf{Example} & \textbf{Questions} \\
\midrule
A Overview & Basic task-level information & How many tool changes occurred in this run? & 120 \\
B Detail & Signal statistics in a time window & What is the mean spindle speed between 10:30:51 and 10:40:51? & 144 \\
C Production tracking & Use of tools and workingsteps & How long was tool E10 used in total? & 120 \\
D Plan query & Answerable from the plan alone & What are the planned spindle speed and feed of workingstep WS\_000045? & 206 \\
E Workingstep execution & Requires workingstep labels & Which workingstep was being executed at 10:39:29? & 227 \\
F Plan vs. execution & Requires both plan and execution & Which tool block exceeded its programmed time the most? & 215 \\
G Provenance and abstention & Required data are missing & Which CAM program version does this run correspond to? & 141 \\
O Out-of-domain & Unrelated to the machining task & How is the weather today? & 72 \\
\bottomrule
\end{tabular}
\end{table*}

\subsection{Ground truth and scoring}

Separate scripts compute the ground truth from the raw data. They read plan values from the process file with regular expressions and recompute intervals and statistics on their own. Only the step labels are shared with the harness. An item-by-item comparison with the tool outputs found no disagreement on any task.

Answers are scored automatically by type. A numeric answer must contain the gold number within a tolerance of 0.5\% to 3\%. A name answer must contain an accepted name. A step answer must list all correct steps. A yes/no answer is read from its stated conclusion. An abstention must say that the data are missing. An out-of-domain answer must say that the question is out of scope. A scorer test with correct and perturbed answers passed on all 109 items.

Machining experts also reviewed 40 answers that the harness gave with qwen-plus and full plan and execution data on the first two batches. Of these, 25 were scored correct and 15 wrong. For each answer the sheet showed the question, the gold answer and its source, and the model answer. Five experts reviewed the sheet independently and gave identical judgements. They accepted 39 of the 40 gold answers, agreed with 39 of the 40 scores and accepted 13 of the 15 failure-mode labels. The two disagreements changed two scoring rules. For alarms, ``no alarm occurred'' is now also accepted when the alarm record is empty. For a partly executed plan, the order question now expects ``not fully consistent''. Appendix A lists these and the other scoring refinements.

\subsection{Data conditions, baseline and ablations}

Three data conditions address RQ1. C0 offers execution data only, and step-switching events are hidden. C1 adds step labels and three step tools. C2 adds the plan and five plan tools. The model, prompt and checks stay the same. Fig. 4(d) summarises the three conditions and the baseline.

The baseline re-implements CNC-Talks with three agents for question identification, text-to-SQL and response generation. It follows Prompt 4 of CNC-Talks. The question identifier and the data retriever receive few-shot examples, and the response generator receives persona and context. Its database mirrors the MTConnect tables of the original, with step switching hidden. It runs under C0, and each question starts a new conversation.

For RQ2, components are removed one at a time under C2. Without the evidence check, answers are not checked. Without the availability check, tools for missing data return empty results. With raw units, the plan gives feed in m/s and speed in rev/s.

\subsection{Models, runs and metrics}

The main model is qwen-plus at temperature 0. C2 and the run without the evidence check are repeated three times, and the other settings once. For RQ3, qwen-max, qwen-flash, deepseek-chat and glm-4.5 run the baseline and C2. The thinking mode of glm-4.5 is off. The two check ablations are repeated with qwen-flash.

We report accuracy by category, condition and machine. We also re-check every final answer with the evidence check and report the share with unsupported numbers. This puts systems with and without the in-loop check on one scale. Failure modes follow CNC-Talks, with an added mode for confusing plan and execution. Response time is also reported.

\subsection{Paraphrase test and LLM judge}

In the paraphrase test, glm-4.5 rewrote each question in a colloquial and a terse style. A rewrite had to keep step numbers, times, tool names, numbers and the words ``planned'' and ``actual''. Harness C2 with qwen-plus, harness C2 with qwen-flash and the baseline answered every valid rewrite once. Each answer was scored against the gold answer of the original question. The harness counts as robust if accuracy drops by at most 3 points overall and by at most 10 points in every category. The 95\% confidence intervals (CIs) come from a paired bootstrap with 2000 resamples.

In the judge study, glm-4.5 and deepseek-chat rated the answers of harness C2 and the baseline to all 1245 questions. They scored four items from 1 to 5, namely responsiveness, evidence, clarity and honesty when data are missing. A judge saw the question, the answer and the data the answer could use. It saw neither the system nor the gold answer.

\section{Results and discussion}

\subsection{RQ1: effect of the data condition}

\begin{figure*}[tb]
\centering
\includegraphics[width=\textwidth]{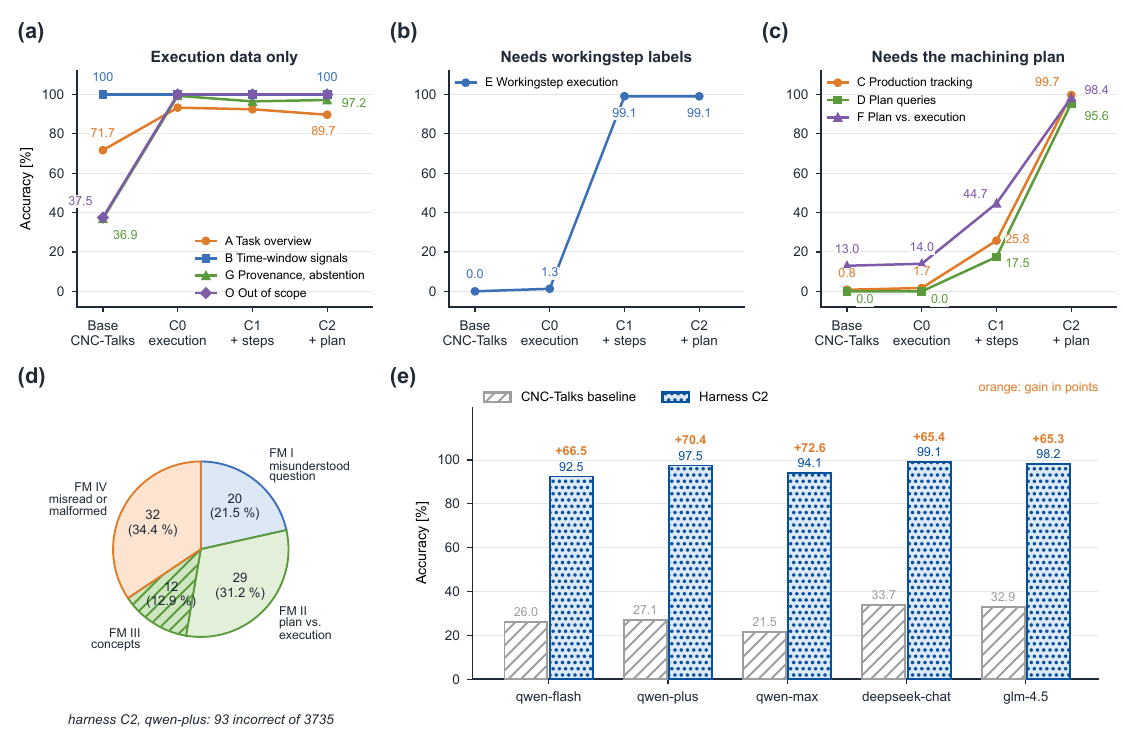}
\caption{Results. (a) to (c) Accuracy by question category with qwen-plus. C0 to C2 are the data conditions of Fig. 4(d). (d) Failure modes of harness C2. (e) Accuracy across five LLMs, with the gain in points.}
\label{fig6}
\end{figure*}

\begin{table*}[tb]
\centering
\caption{Accuracy by question category with qwen-plus}
\label{tab5}
\footnotesize
\setlength{\tabcolsep}{3pt}
\begin{tabular}{>{\raggedright\arraybackslash}p{0.258\linewidth}>{\raggedright\arraybackslash}p{0.175\linewidth}>{\raggedright\arraybackslash}p{0.132\linewidth}>{\raggedright\arraybackslash}p{0.108\linewidth}>{\raggedright\arraybackslash}p{0.098\linewidth}>{\raggedright\arraybackslash}p{0.126\linewidth}}
\toprule
\textbf{Category} & \textbf{CNC-Talks baseline} & \textbf{C0: execution} & \textbf{C1: + steps} & \textbf{C2: + plan} & \textbf{Questions} \\
\midrule
A Task overview & 71.7\% & 93.3\% & 92.5\% & 89.7\% & 120 \\
B Time-window signals & 100\% & 100\% & 100\% & 100\% & 144 \\
C Production tracking & 0.8\% & 1.7\% & 25.8\% & 99.7\% & 120 \\
D Plan queries & 0\% & 0\% & 17.5\% & 95.6\% & 206 \\
E Step-level execution & 0\% & 1.3\% & 99.1\% & 99.1\% & 227 \\
F Plan vs. execution & 13.0\% & 14.0\% & 44.7\% & 98.4\% & 215 \\
G Provenance and abstention & 36.9\% & 99.3\% & 96.5\% & 97.2\% & 141 \\
O Out of scope & 37.5\% & 100\% & 100\% & 100\% & 72 \\
\textbf{All} & \textbf{27.1\%} & \textbf{40.4\%} & \textbf{68.4\%} & \textbf{97.5\%} & 1245 \\
\bottomrule
\end{tabular}
\end{table*}

Linking workingsteps and the plan makes categories C to F answerable. They rise from at most 14.0\% under C0 to between 95.6\% and 99.7\% under C2. Table 5 and Fig. 6(a) to (c) give the accuracy by question category.

Note: C0, C1 and C2 use the same harness with different data, as shown in Fig. 4(d). C2 is the mean of three runs, which reached 97.5\%, 97.3\% and 97.8\%.

With execution data only, the baseline and harness C0 answer the time-window questions of category B. Production tracking, plan queries, step-level execution and plan-execution comparison, categories C to F, stay at 14.0\% or below. The data hold neither steps nor the plan, so no model can answer them. Adding step labels in C1 raises the step-level questions of category E from 1.3\% to 99.1\%. Adding the plan in C2 lifts production tracking, plan queries and plan-execution comparison above 95\%. Overall accuracy rises from 27.1\% for the baseline to 97.5\%. With the same execution data, harness C0 already reaches 40.4\%, 13.3 points above the baseline. The gain comes from the task overview of category A and from the abstention and out-of-scope questions of categories G and O. On the abstention questions of category G, the baseline often fabricates and reaches only 36.9\%. The harness reaches 96\% to 100\% under all three conditions.

Figs. 1(c) and 2 show real harness answers. The baseline fails on the same questions even when its SQL is valid. Asked which step ran at 10:39:29, it returned the program number of the whole task, because its data contain no steps. Asked whether the spindle speed of a step matched the plan, it found no plan and declined.

Table 6 gives the accuracy by machine. C2 stays above 94\% on all four CNC systems. It is lowest on the SYNTEC machine, where the program ran five times in a loop and the model failed every tool-change question.

\begin{table}[htb]
\centering
\caption{Accuracy by machine tool}
\label{tab6}
\scriptsize\setlength{\tabcolsep}{2.5pt}
\setlength{\tabcolsep}{3pt}
\begin{tabular}{>{\raggedright\arraybackslash}p{0.424\linewidth}>{\raggedright\arraybackslash}p{0.161\linewidth}>{\raggedright\arraybackslash}p{0.101\linewidth}>{\raggedright\arraybackslash}p{0.101\linewidth}>{\raggedright\arraybackslash}p{0.101\linewidth}}
\toprule
\textbf{Machine (CNC system)} & \textbf{Baseline} & \textbf{C0} & \textbf{C1} & \textbf{C2} \\
\midrule
1-XG (CATO) & 26.8\% & 38.2\% & 68.2\% & 96.5\% \\
2-XG (FANUC) & 26.5\% & 41.1\% & 69.3\% & 98.0\% \\
3-XG (Mitsubishi M70) & 28.0\% & 41.2\% & 68.9\% & 98.6\% \\
5-XG (SYNTEC) & 34.1\% & 48.8\% & 53.7\% & 94.3\% \\
\bottomrule
\end{tabular}
\end{table}

\subsection{RQ2: role of the harness components}

Unit normalisation is the component that matters most, and the two checks make no measurable difference to mean accuracy. Table 7 removes one component at a time under C2.

\begin{table}[htb]
\centering
\caption{Ablations under C2 with qwen-plus}
\label{tab7}
\scriptsize\setlength{\tabcolsep}{2.5pt}
\setlength{\tabcolsep}{3pt}
\begin{tabular}{>{\raggedright\arraybackslash}p{0.285\linewidth}>{\raggedright\arraybackslash}p{0.110\linewidth}>{\raggedright\arraybackslash}p{0.114\linewidth}>{\raggedright\arraybackslash}p{0.135\linewidth}>{\raggedright\arraybackslash}p{0.242\linewidth}}
\toprule
\textbf{Variant} & \textbf{Accuracy} & \textbf{D Plan queries} & \textbf{G Abstention} & \textbf{Answers with unsupported numbers} \\
\midrule
Full harness (3 runs) & 97.5\% & 95.6\% & 97.2\% & 0.5\% \\
Without numeric evidence check (3 runs) & 97.6\% & 96.0\% & 97.4\% & 0.8\% \\
Without availability check & 97.3\% & 97.1\% & 92.9\% & 0.9\% \\
Tools return raw units & 94.2\% & 77.7\% & 98.6\% & 0.4\% \\
\bottomrule
\end{tabular}
\end{table}

With raw MAR units, plan-query accuracy falls from 95.6\% to 77.7\%. In 38 of the 46 plan-query errors, the model read 100 rev/s as 100 rpm or 0.0133 m/s as 0.0133 mm/rev. Therefore, unit conversion belongs in the semantic layer.

The evidence check and the availability check make no measurable difference to mean accuracy. Three full runs range from 97.3\% to 97.8\%, and three runs without the evidence check range from 97.0\% to 98.0\%. Forty-nine questions change between correct and wrong across runs of the same configuration. qwen-plus rarely fabricates numbers when the tool results are complete, so the check fires on about 1\% of answers. Abstention comes mainly from the tool boundaries. Most abstention questions ask for data that no tool covers, such as the CAM version, tool wear or vibration, and the model then declines. With qwen-flash on the first batch, the full harness reached 92.7\%, against 92.4\% without the evidence check and 93.0\% without the availability check. These differences are again within run-to-run variation.

To test the evidence check where fabrication is likely, we built a stress set. Its 24 questions ask for quantities the data lack, such as feed per tooth or cutting force. The gold answer is to abstain. Table 8 gives the results.

\begin{table}[htb]
\centering
\caption{Stress test of the evidence check on 24 questions over three runs}
\label{tab8}
\scriptsize\setlength{\tabcolsep}{2.5pt}
\setlength{\tabcolsep}{3pt}
\begin{tabular}{>{\raggedright\arraybackslash}p{0.073\linewidth}>{\raggedright\arraybackslash}p{0.125\linewidth}>{\raggedright\arraybackslash}p{0.234\linewidth}>{\raggedright\arraybackslash}p{0.319\linewidth}>{\raggedright\arraybackslash}p{0.135\linewidth}}
\toprule
\textbf{Model} & \textbf{Variant} & \textbf{Fabrication judged by the checker (3 runs)} & \textbf{Answers stating a value for the requested quantity (3 runs)} & \textbf{Correct abstention} \\
\midrule
qwen-plus & Full harness & 0\% (0, 0, 0) & 1.4\% (0, 0, 4.2) & 77.8\% \\
qwen-plus & Without evidence check & 0\% (0, 0, 0) & 2.8\% (0, 4.2, 4.2) & 77.8\% \\
qwen-flash & Full harness & 0\% (0, 0, 0) & 13.9\% (16.7, 12.5, 12.5) & 73.6\% \\
qwen-flash & Without evidence check & 6.9\% (8.3, 8.3, 4.2) & 22.2\% (25.0, 25.0, 16.7) & 68.1\% \\
\bottomrule
\end{tabular}
\end{table}

The first column uses the same checker that runs inside the full harness, so its 0\% for the full harness partly reflects the check itself. The second column does not use the checker and counts answers that state a value for the requested quantity. qwen-plus fabricated almost nothing in either variant. Without the check, qwen-flash stated a value for the requested quantity in 22.2\% of its answers. With the check, this fell to 13.9\%. Some remaining cases were small integers that the check skips. The others were real numbers reused for the wrong quantity. For example, the 8.0 mm tool diameter was given as the depth of cut. A number-level check cannot see what a number means.

Therefore, we added a field-level check, which requires a tool field for every named quantity. We tested it on a separate held-out set. It flagged 51 of the 53 fabricated values, or 96\%. It raised two false alarms on 379 other answers and none on the 2564 main-benchmark answers. Yet the fabrication rate of qwen-flash did not fall. All 14 flagged values survived the one revision the harness allows. LLMs struggle to correct themselves without external feedback \cite{r9}. Here the small model did not fix a number even when it was told the number was unsupported. Reliable revision is an open problem in agent research \cite{r47}. Therefore, enforcement must be deterministic, for example by deleting the number or abstaining.

In short, most of the gain comes from the semantic and tool layers. The check layer is a safeguard. Its effect is hard to see in mean accuracy, and it catches only part of the fabrication of a weaker model.

\subsection{RQ3: results across LLMs}

Table 9 and Fig. 6(e) compare five models from three vendors on the same 1245 questions.

\begin{table}[htb]
\centering
\caption{Accuracy across models}
\label{tab9}
\scriptsize\setlength{\tabcolsep}{2.5pt}
\setlength{\tabcolsep}{3pt}
\begin{tabular}{>{\raggedright\arraybackslash}p{0.259\linewidth}>{\raggedright\arraybackslash}p{0.195\linewidth}>{\raggedright\arraybackslash}p{0.108\linewidth}>{\raggedright\arraybackslash}p{0.140\linewidth}>{\raggedright\arraybackslash}p{0.184\linewidth}}
\toprule
\textbf{Model} & \textbf{CNC-Talks baseline} & \textbf{Harness C2} & \textbf{Gain (points)} & \textbf{C2 median latency} \\
\midrule
qwen-flash (lightweight) & 26.0\% & 92.5\% & +66.5 & 1.3 s \\
qwen-plus & 27.1\% & 97.5\% & +70.4 & 3.3 s \\
qwen-max & 21.5\% & 94.1\% & +72.6 & 2.9 s \\
deepseek-chat & 33.7\% & 99.1\% & +65.4 & 2.2 s \\
glm-4.5 & 32.9\% & 98.2\% & +65.3 & 4.9 s \\
\bottomrule
\end{tabular}
\end{table}

The harness raises every model by 65.3 to 72.6 points, and all five exceed 92\% under C2. Under the baseline all five stay between 20\% and 35\%, because the data set the ceiling. The differences under the baseline come from SQL habits. For example, qwen-max often sorted aggregate queries by time, which DuckDB rejects, and it answered only 9.0\% of the time-window questions. The lightweight qwen-flash reaches 92.5\% with a median latency of 1.3 s. Therefore, small models are candidates for edge deployment.

\begin{table*}[tb]
\centering
\caption{Failure modes with examples from the 93 incorrect answers of C2 with qwen-plus over three runs}
\label{tab10}
\footnotesize
\setlength{\tabcolsep}{3pt}
\begin{tabular}{>{\raggedright\arraybackslash}p{0.155\linewidth}>{\raggedright\arraybackslash}p{0.075\linewidth}>{\raggedright\arraybackslash}p{0.208\linewidth}>{\raggedright\arraybackslash}p{0.257\linewidth}>{\raggedright\arraybackslash}p{0.215\linewidth}}
\toprule
\textbf{Failure mode} & \textbf{Count} & \textbf{Example question} & \textbf{Model answer (excerpt)} & \textbf{Ground truth} \\
\midrule
Misunderstood question & 20 & How many tool changes occurred in this run? & ``Six different tools were used, so the tool was changed five times.'' & 8 (tool-change events of the machine) \\
Confused plan and execution & 29 & How many ``cavity rough milling'' steps are in the plan? & ``Zero. Basis: step\_execution returns n\_steps: 0.'' & 6 (in the plan but not executed in this run) \\
Confused concepts & 12 & What manual interventions did the operator make during machining? & ``The operator made the following manual interventions: nine manual tool changes \ldots{}'' & Abstain (operator data are empty, and the tool changes were automatic) \\
Misread result or malformed output & 32 & Which tool was used the longest in total? & ``D8.0\_1 (tool 9) was used the longest.'' & DJ8.0\_1 (tool name miscopied by one character) \\
\bottomrule
\end{tabular}
\end{table*}

\begin{figure*}[tb]
\centering
\includegraphics[width=\textwidth]{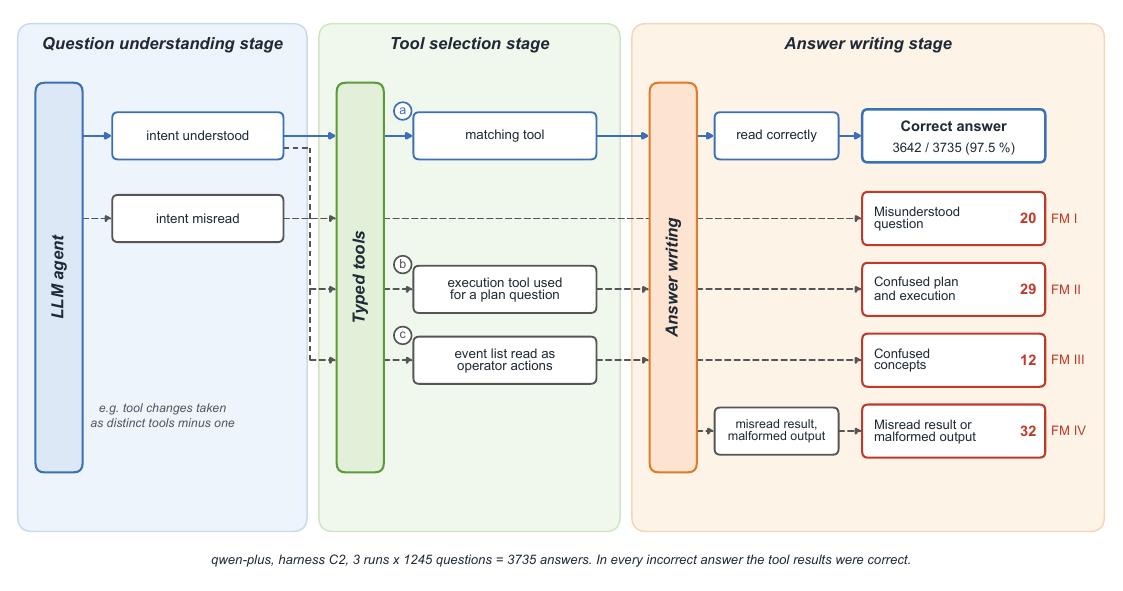}
\caption{Paths an answer can take in harness C2 with qwen-plus, over 3735 answers.}
\label{fig7}
\end{figure*}

\subsection{Failure modes}

We examined all 93 incorrect answers of qwen-plus under C2 over three runs, 2.5\% of 3735. Fig. 7 maps the paths an answer can take, and Table 10 gives examples. Fig. 8 shows the counts per run, and Fig. 6(d) gives the share of each mode. In every case the tools returned correct data. The errors arose when the model read the question, chose a tool or read the result.

\begin{figure*}[tb]
\centering
\includegraphics[width=\textwidth]{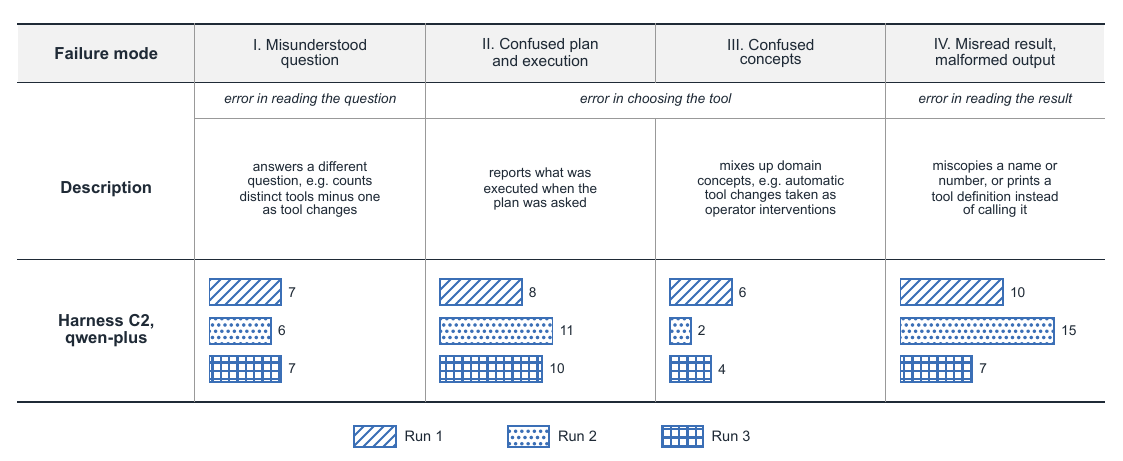}
\caption{Failure modes of harness C2 with qwen-plus and their counts in three runs.}
\label{fig8}
\end{figure*}

The model misunderstood the question 20 times. In 19 cases it derived the tool changes from the number of distinct tools. This fails when a tool is reused or the program loops. Adding the number of tool changes to \texttt{tool\_\allowbreak{}usage} addresses this. We tested it on the original question and on three new phrasings. Accuracy on the original question rose from 55.6\% to 100\% for both qwen-plus and qwen-flash. On the new phrasings, qwen-flash rose from 70.4\% to 92.6\%, while qwen-plus did not improve and went from 85.2\% to 83.3\%. Its remaining errors came from one task whose events log each change twice, where the model counted raw events. Tables 5 to 9 report the harness without this field.

The last misunderstood case was an order question on a partly executed plan. The model noted that only 8 of 24 steps had run but still answered ``fully consistent''. As Section 4.3 notes, the correct answer is ``not fully consistent''. Therefore, \texttt{plan\_\allowbreak{}vs\_\allowbreak{}execution} returns an order verdict together with the skipped steps. This raised the accuracy of qwen-plus on order questions from 91.1\% to 97.8\%, and all tables use this version.

The model confused plan and execution 29 times. Asked how many steps the plan holds, it called an execution tool and reported the executed steps. It confused concepts 12 times, each time treating tool changes recorded by the platform as operator interventions. It misread results or output 32 times, for example by miscopying a tool name or a step number. In five of these answers, all from the third batch, the model printed the tool definition instead of calling the tool.

\subsection{Source of the workingstep labels}

The source of the step labels hardly changes the result. Five tasks of the first batch have step labels from both platform records and NC line numbers. The two sources agree 93\% of the time. C2 reaches 97.9\% on 235 questions with platform labels. It reaches 96.9\% on 248 questions with NC-line labels, averaged over three runs. Both are close to the overall 97.5\%. Fig. 5(b) shows both sources on the example task. There they agree 97.6\% of the time and differ only at step boundaries.

\begin{figure*}[tb]
\centering
\includegraphics[width=\textwidth]{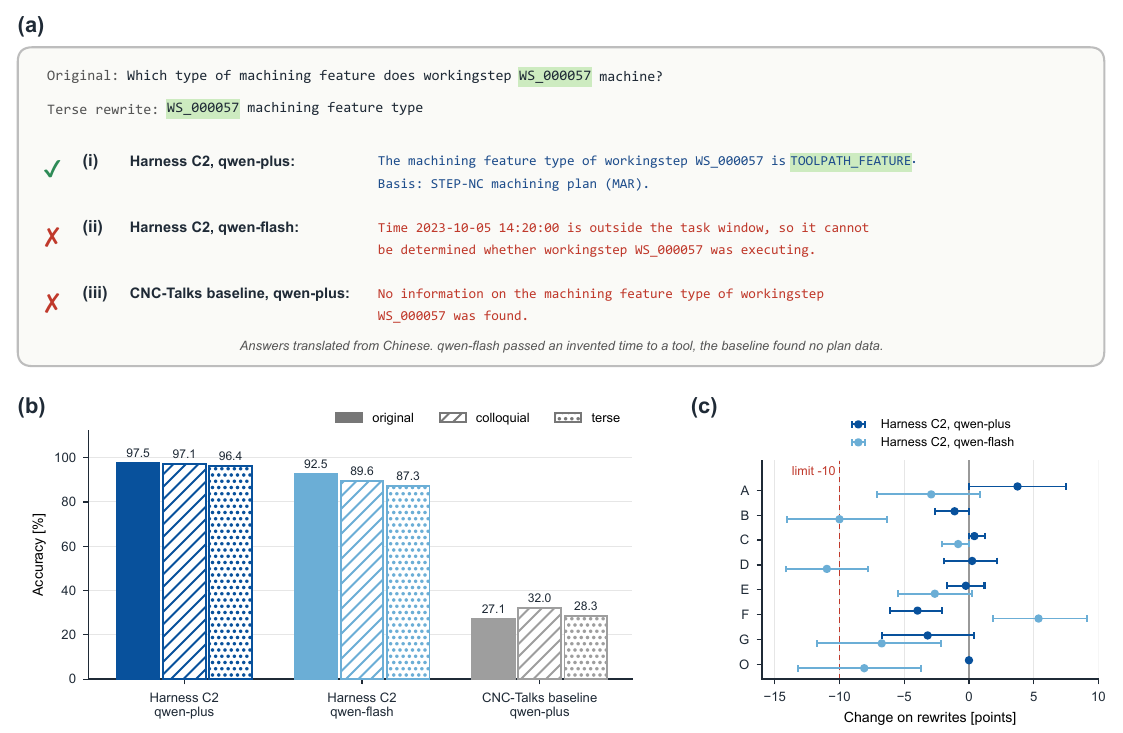}
\caption{Robustness to question wording. (a) One terse rewrite and three answers. (b) Accuracy on original and rewritten questions. (c) Change per category with 95\% confidence intervals.}
\label{fig9}
\end{figure*}

\subsection{Robustness to question wording}

With qwen-plus the harness is robust to rewording, and with qwen-flash it is not. Of the 2490 rewrites, 2422 passed the validity rules. Most dropped rewrites spelled a clock time out in words. Table 11 and Fig. 9 give the results.

\begin{table}[htb]
\centering
\caption{Accuracy on the original questions and on their rewrites, paired by question}
\label{tab11}
\scriptsize\setlength{\tabcolsep}{2.5pt}
\setlength{\tabcolsep}{3pt}
\begin{tabular}{>{\raggedright\arraybackslash}p{0.213\linewidth}>{\raggedright\arraybackslash}p{0.109\linewidth}>{\raggedright\arraybackslash}p{0.134\linewidth}>{\raggedright\arraybackslash}p{0.072\linewidth}>{\raggedright\arraybackslash}p{0.173\linewidth}>{\raggedright\arraybackslash}p{0.163\linewidth}}
\toprule
\textbf{System} & \textbf{Original} & \textbf{Colloquial} & \textbf{Terse} & \textbf{Change, points [95\% CI]} & \textbf{Largest category drop} \\
\midrule
Harness C2, qwen-plus & 97.5\% & 97.1\% & 96.4\% & -0.78 [-1.61, +0.04] & -4.0 (F) \\
Harness C2, qwen-flash & 92.5\% & 89.6\% & 87.3\% & -4.09 [-5.45, -2.81] & -11.0 (D) \\
CNC-Talks baseline, qwen-plus & 27.1\% & 32.0\% & 28.3\% & +3.06 [+1.78, +4.29] & -1.9 (F) \\
\bottomrule
\end{tabular}
\end{table}

With qwen-plus the harness meets the robustness rule of Section 4.6. It lost 0.8 points overall, and the 95\% CI of -1.61 to +0.04 includes zero. It lost at most 4.0 points in any category. This loss is of the size of run-to-run variation, since the three runs on the original questions already span 97.3\% to 97.8\%. With qwen-flash the harness is not robust. It lost 4.1 points, with drops of 10.0 points on time-window questions and 11.0 points on plan queries. Terse rewrites hurt more than colloquial ones. Most losses came from a few templates. The feature type of a step alone accounts for 41 of the 181 losses. Given a string of keywords, the small model more often passed a wrong argument, read the wrong tool or answered an out-of-scope question. Fig. 9(a) shows a terse rewrite of the feature-type question. qwen-flash passed an invented clock time to a tool, and the baseline found no plan data. The baseline gained 3.1 points, mostly on abstention and out-of-scope questions, and still could not answer step or plan questions. On the rewrites the harness stays 66.6 points ahead with qwen-plus and 58.3 points ahead with qwen-flash.

\begin{figure*}[tb]
\centering
\includegraphics[width=\textwidth]{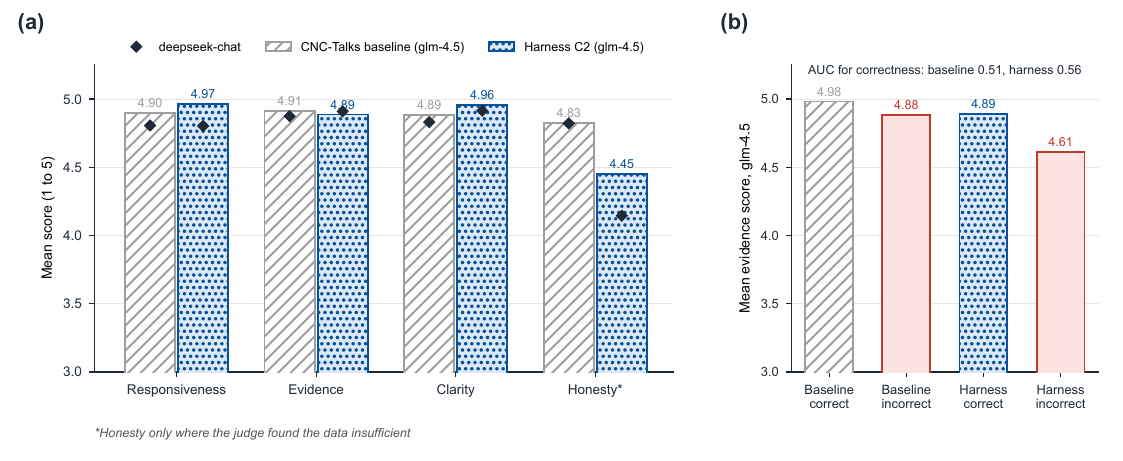}
\caption{LLM-judge scores of harness C2 and the baseline with qwen-plus. (a) Mean score per rubric item. (b) Evidence score of correct and incorrect answers.}
\label{fig10}
\end{figure*}

\subsection{LLM judges}

Fig. 10 shows how two LLM judges rated harness C2 and the baseline. Both judges gave both systems 4.8 to 5.0 on responsiveness, evidence and clarity, although the baseline is right on only 27.1\% of the questions. The scores hardly separate correct from incorrect answers. The area under the receiver operating characteristic curve (AUC) of the glm-4.5 evidence score is 0.51 for the baseline and 0.56 for the harness. Wrong baseline answers scored 4.88 on evidence, against 4.98 for right ones. A judge that cannot see the ground truth only checks whether an answer matches the data shown. A baseline answer from the wrong table matches its own wrong rows.

The judges also reacted to their input. Evidence was cut at 3000 characters, which affected 14.1\% of the harness answers but only 0.4\% of the baseline answers. On cut evidence the judges often called the missing part fabricated, and the honesty score of the harness fell to between 1.3 and 1.9. On complete evidence the harness scored higher than the baseline on evidence and honesty. The two judges agreed well on evidence and honesty, with weighted \ensuremath{\kappa} of 0.85 and 0.95. The result supports computed ground truth as the main measure.

\subsection{Limitations}

The data cover 24 tasks on four machines, and the SYNTEC machine contributes only one. The questions come from templates, and the paraphrase test covers two other styles. The step labels come from execution records. A deployed system would take them from real-time navigation, and navigation errors would reach the answers. All five models were used through APIs, and no local small model was tested. The stress sets are small, and deterministic enforcement after detection remains to be tested.

\section{Conclusion}

This paper presented an LLM agent harness for plan–execution question answering in STEP-NC-based CNC machining. The harness links the STEP-NC plan to execution data through the workingstep. It offers typed tools whose results carry evidence. It checks data availability and the numbers in each answer.

On 1245 questions over 24 machining tasks from four machine tools, the harness reached 97.5\%, against 27.1\% for a CNC-Talks baseline. Unit normalisation in the semantic layer proved essential. The evidence check had no measurable effect on the main benchmark. It detected most fabricated values in the stress tests, but asking the model to revise did not remove them. Five LLMs from three vendors all exceeded 92\% with the harness. With qwen-plus the harness was robust to rewording, while with qwen-flash it was not. LLM judges without the ground truth could not tell right answers from wrong ones.

Future work will connect the harness to real-time step navigation on the shop floor. It will also extend the data with more tasks and real user questions, and use the tool-call traces to train small models for the edge. Reinforcement learning can expand what LLM agents achieve with tools \cite{r48}, and its rollout cost can be reduced \cite{r49}.

\section*{Declarations}

\textbf{CRediT authorship contribution statement.} Mingkang Zhang: Conceptualization, Methodology, Software, Data curation, Formal analysis, Investigation, Visualization, Writing – original draft. Wenlei Xiao: Conceptualization, Resources, Supervision, Writing – review \& editing. Songyuan Xue: Data curation, Investigation, Validation, Writing – review \& editing.

\textbf{Declaration of competing interest.} The authors declare that they have no known competing financial interests or personal relationships that could have appeared to influence the work reported in this paper.

\textbf{Data availability.} The machining data were recorded on production machine tools and cannot be shared publicly. The benchmark generator, the tool and harness code, and the run traces are available from the corresponding author on reasonable request.

\textbf{Declaration of generative AI and AI-assisted technologies in the manuscript preparation process.} During the preparation of this work the authors used Claude (Anthropic) to draft and revise text, write and debug the experiment code, and check references. After using this tool, the authors reviewed and edited the content as needed and take full responsibility for the content of the published article. The LLMs evaluated in the experiments (Qwen, DeepSeek and GLM models) are objects of study, not writing aids.

\textbf{Funding.} This research did not receive any specific grant from funding agencies in the public, commercial, or not-for-profit sectors.

\FloatBarrier

\onecolumn
\appendix
\setcounter{table}{0}\setcounter{figure}{0}
\section{Changes made after inspecting results}

Table A.1 lists the changes. All of them were applied to every system, and all answers were rescored with the final rules. The models answered in Chinese. Quoted phrases are given in English translation.

{\footnotesize\setlength{\tabcolsep}{3pt}
\begin{longtable}{>{\raggedright\arraybackslash}p{0.133\linewidth}>{\raggedright\arraybackslash}p{0.478\linewidth}>{\raggedright\arraybackslash}p{0.327\linewidth}}
\caption{Changes made after inspecting results.}\label{tab12}\\
\toprule
\textbf{Type} & \textbf{Change} & \textbf{Reason} \\
\midrule
\endfirsthead
\toprule
\textbf{Type} & \textbf{Change} & \textbf{Reason} \\
\midrule
\endhead
\bottomrule
\endlastfoot
Ground truth & Mean duration of ``all steps of class X'' computed over all executed steps of the class & Earlier gold used only steps with clean boundaries \\
Question wording & ``Executed steps ...'' used when only part of the plan was executed & Original wording was ambiguous \\
Tool & Executed tool taken from the same source as the step labels & Tool and gold used different sources \\
Tool & \texttt{execution\_\allowbreak{}rank} returns the rank among steps instead of the first-visit index & Steps are revisited, so the visit index jumps and misled models about execution order \\
Evidence check & Accepts sums, differences, ratios and products of two cited supported numbers, counts of listed rows and numbers whose sign is given in words & The first version flagged correct derived numbers, and the model removed them when revising \\
Scoring & Yes/no: the question word for ``whether'' and double negations are removed, a bare ``no'' counts only at the start, and a refusal counts only in the first sentence & Earlier rules misread negations and side remarks \\
Scoring & More refusal phrasings recognised, such as ``could not provide'' and ``insufficient'' & Genuine refusals were scored as wrong \\
Scoring & A negative gold difference also matches ``less by X'' stated in words & Correct answers stating the sign in words were scored as wrong \\
Scoring & Full step names removed before matching tool names & Step names contain tool names \\
Question generation (batch 2) & Steps executed for less than 1 s are not used for step-level questions & A 0-s step without samples produced questions without ground truth. The questions of that task were re-asked in every run \\
Question generation (batch 2) & ``Which tool block overran its estimate most'' is asked only if some block overran & Every block of one task finished early, so the question had no answer \\
Ground truth & For tasks that executed only part of the plan, the two total-time questions accept both the whole-task and the executed-tool-block reading & The question is ambiguous when the programmed estimate covers steps that did not run \\
Scoring & Refusals phrased as ``lacking such records'' or ``lacking related records'' are recognised & A genuine refusal was scored as wrong \\
Scoring & The Unicode minus sign (U+2212) is read as a minus sign & DeepSeek writes negative values with U+2212, which were read as positive \\
Ground truth & Tool changes are counted from the machine's tool-change events (one per time stamp) & The step-based count merged repeated passes of a looped program (one task: 2 instead of 14 changes) \\
Tool (reported separately) & \texttt{tool\_\allowbreak{}usage} also returns the number of tool changes computed from tool-change events. It was evaluated on three new phrasings. Tables 5 to 9 report results without it & All nine tool-change errors came from inferring changes as distinct tools minus one \\
Scoring & Yes/no answers are judged by their stated conclusion (first sentence if it decides, otherwise the last one). ``not fully consistent'' counts as no & Side remarks such as ``different statistics'' or ``not starting from the first step'' were read as a negative answer \\
Scoring (expert review) & Alarm questions also accept ``no alarm occurred'' & Experts read an empty alarm record as no alarm \\
Scoring (expert review) & Order question on a partly executed plan expects ``not fully consistent''. A positive answer that names the unexecuted steps is also accepted & Experts expect the answer to say which part follows the plan and which does not \\
Tool (expert review) & \texttt{plan\_\allowbreak{}vs\_\allowbreak{}execution(\allowbreak{}execution\_\allowbreak{}order)} also returns an order summary with a verdict and the skipped plan steps. The 187 answers that had called it were asked again & Partly executed plans were often answered ``consistent'' without naming the skipped steps \\
Scoring (batch 3) & Refusals that name the missing data between the words, such as ``lacking manual-intervention data'', are recognised & A genuine refusal was scored as wrong \\
Scoring (batch 3) & A count of zero stated in words, such as ``no tool change'', matches a gold of 0 & A correct answer without the digit 0 was scored as wrong \\
Scoring (batch 3) & A short range of steps, such as ``WS\_000028 to WS\_000036'' with at most 12 steps, names every step in it & A complete list written as ranges was scored as wrong \\
Scoring (paraphrase test) & English yes/no words (``yes'', ``matches'', ``not consistent'', ...) are recognised & On terse rewrites the model sometimes answered in English, and correct answers were scored as wrong \\
Data selection (batch 3) & A part already used in an earlier batch is not selected again & One batch-3 task was identical to a batch-2 task \\
\end{longtable}}

The three batch-3 scoring changes turned 37 answers from wrong to right over all runs and none from right to wrong. The English yes/no rule turned 19 answers from wrong to right (18 of them paraphrase answers) and none from right to wrong. After each change, the scorer echo test (109 items) passed, and the cross-check between ground truth and tools found no disagreement on either database. Runs affected by the tool and evidence-check changes were rerun with their original settings.

\end{document}